\documentclass[aps,pre,twocolumn,superscriptaddress,nofootinbib,10pt]{revtex4-2}
\usepackage{graphicx}
\usepackage{xcolor}
\usepackage{amsmath}
\usepackage[T1]{fontenc}
\usepackage{lmodern}
\usepackage{amssymb}
\usepackage{url}

\newcommand{\dt}{d_s(t)}
\newcommand{\SM}{SM}
\newcommand{\nm}[1]{\textsf{#1}}
\newcommand{\LQ}{\nm{LocQuad}}

\newcommand{\MLP}{\nm{MonoLP}}

\makeatletter\renewcommand\p@subsection{\thesection.}\makeatother

\begin{document}

\title{Positivity bounds and a certified crossover test for the spectral dimension from sampled random walks}

\author{Adam Faust}
\affiliation{MOBLUEHQ, Inc., Long Grove, Illinois, USA}
\date{30 November 2026}

\begin{abstract}
The spectral dimension $d_s(t)=-2\,d\ln P/d\ln t$ is read from the return probability $P(t)$ of a random walk. When $P(t)$ can only be sampled by walks, as for graphs that can be queried but not stored or experiments that count returns, its error bars need a guarantee. Because the return probability of a lazy walk is a positive mixture of decaying exponentials, linear programming over all such mixtures that fit a confidence box for the return counts bounds $d_s(t)$ with no smoothing bandwidth and no parametric curve; the coverage of these bands is measured, not certified. A global test then declares a crossover only when every admissible mixture drops by more than a margin. For independent, uniformly started lazy walks on a connected undirected graph, with the number of walkers and the time grid fixed in advance, an exact Clopper--Pearson box and a certified check of off-grid measures make its false-declaration probability at most 5\% at any number of walkers; for ensembles of geometries we evaluate a bootstrap box empirically, with no finite-sample guarantee. On products of cycles it declared a 2D-to-1D crossover in 1, 85 and 100 of 100 datasets at 8, 32 and 128 walkers per node, with no false declaration in 900 null datasets (the level itself is a theorem). In our crossover benchmarks, estimators with a persistent bias (a smoothing band, and the global fits common in triangulation studies) lose coverage as walkers are added; forward differences keep near-nominal coverage at these budgets and central differences undercover modestly. Limits: near the margin the procedures we tested made no detections up to 4096 walkers per node, the registered level bar there failed for lack of datasets, and the certified global test was not run. Where the operator is available, stochastic Lanczos quadrature was more efficient in our scale test.
\end{abstract}

\maketitle

\section{Introduction}
The spectral dimension $\dt=-2\,d\ln P(t)/d\ln t$, with $P(t)$ the probability that a random walk is back at its start after $t$ steps, is the effective dimension seen by diffusion at scale $t$. Its running with $t$ carries physical claims in quantum gravity \cite{ajl2005,laiho2017,belenchia2016,carlip2015} and in network science \cite{millan2021,grimaldi2026}.

\emph{What this paper gives.} For settings where $P(t)$ can only be sampled by walks, a method that bounds $\dt$ at each time using only the fact that $P(t)$ is a positive mixture of exponentials, with no bandwidth or curve model. It also tests for a crossover with a false-declaration probability of at most 5\% at any sample size, abstaining when the data cannot decide.

\emph{Who needs it.} Where the spectrum or the exact $P(t)$ can be computed there is no noise and none of this is needed: for a few thousand nodes a dense eigensolve takes seconds (\SM\ Sec.~\ref{S-sup:t2}). Where the operator is available, even at $N\sim10^6$, stochastic Lanczos quadrature (SLQ) \cite{ubaru2017} is a strong alternative (Sec.~\ref{sec:t3scale}). The certified test is for settings where return probabilities must be estimated from sampled walks: graphs that can be queried with uniform node sampling and known size, and experiments that count returns. The positivity bounds also apply to mean return curves of sampled geometries, but our ensemble uncertainty procedure is not certified. In causal and Euclidean dynamical triangulations the diffusion is usually exact on each configuration, but configurations are sampled by Monte Carlo and start simplices within them \cite{ajl2005,cooperman2019,lollruijl2015}, and $d_s$ is read from a log-derivative or a fit over a window \cite{laiho2017}. Network studies fit power laws to the returns of sampled walkers \cite{millan2021}. There the error bar on $\dt$ is a statistical object. The exact finite-sample level needs independent walkers with uniform starts on one graph; for an ensemble of geometries the same bounds use a bootstrap box with no finite-sample guarantee (Sec.~\ref{sec:nodrop}).

\emph{What is new.} Using the positivity of a spectral measure with noisy data is established: strict bounds \cite{stark1992}, shape-constrained unfolding \cite{kuusela2017}, nonnegative fits of relaxation spectra \cite{whittall1989}, and bounds for lattice correlators \cite{lawrence2024,mutzel2026,lehner2026}. The general confidence-set framework, including nonlinear functionals and simultaneous inference over one region, is established \cite{evans2002}. New here, as far as we found, and all applications of that framework, are: (i) the target, $\dt$, is a \emph{ratio} of two linear functionals, reduced to linear programming by a Charnes--Cooper transformation \cite{charnes1962}, together with its change between two times; (ii) the data region is a \emph{box from binomial walker counts}, which gives a finite-sample level with no Gaussian approximation; and (iii) a \emph{two-time drop test that abstains} unless no admissible measure avoids a drop.

\section{Setup}\label{sec:bench}
We use the lazy walk $S=(I+D^{-1}A)/2$ on a graph of $N$ nodes and $q(t)=\mathrm{tr}(S^t)/N$, the return probability averaged over start nodes; $\hat q(t)$ is the fraction of walkers back at their start. With spectrum $\{\lambda_k\}$ of $S$, the exact curve is $d(t)=-2t\sum_k\lambda_k^t\ln\lambda_k/\sum_k\lambda_k^t$, which we use only to score; at non-integer $t$, $q$ and $d$ mean this spectral extension. \emph{Controls}, with near-constant $d$, are rings and 2D and 3D tori. \emph{Crossovers} are the products $C_L\times C_{16}$, on which $d(t)$ falls from 2 to 1 between $t\approx100$ and 400, and $C_L\times C_8^2$, on which it falls from 3 to 1 between $t\approx30$ and 190. A dataset has $8N$, $32N$ or $128N$ independent walkers started uniformly (8, 32 and 128 walkers per node). Returns are recorded at $t=24\times2^j$ and $34\times2^j$, so successive times differ by a factor of about $\sqrt2$. The usable window is the initial run of grid times with at least 30 returns and $N\hat q\ge6$, which stops before the walk equilibrates. Intervals in parentheses are Clopper--Pearson (CP) 95\% intervals \cite{clopper1934}. Details are in \SM\ Sec.~\ref{S-sup:bench}. Simultaneous coverage means coverage at every grid time of the window, not between grid times. CONFIRMATORY marks results scored against bars fixed before the run; EXPLORATORY marks the rest.

\section{Bounds from positivity}\label{sec:pos}\label{sec:e7}
For the lazy walk the eigenvalues of $S$ lie in $[0,1]$. With $s=-\ln\lambda$,
\begin{equation}
q(t)=\int_{[0,\infty]} e^{-st}\,d\nu(s),\qquad \nu\ge0,
\label{eq:cm}
\end{equation}
with total mass one and mass at least $1/N$ at $s=0$ (the stationary state); in $x=e^{-s}$ the values $q(t)$ at integer $t$ are moments of a positive measure on $[0,1]$, a truncated Hausdorff moment problem. The spectral dimension is a ratio of two linear functionals of the same measure, $d(t)=2t\int se^{-st}d\nu/\int e^{-st}d\nu$. The band we call \MLP{} takes a simultaneous confidence box for $q$ at the grid times and ideally reports, at each window time, the smallest and largest $d(t)$ over \emph{all} measures of the form~(\ref{eq:cm}) that fit the box; our implementation approximates these endpoints on a finite grid of atoms. Each endpoint is a linear-fractional programme, solved as a linear programme by the Charnes--Cooper transformation (\SM\ Sec.~\ref{S-sup:e7}). There is no bandwidth, no derivative bound and no sample split, and a window of two points is enough. If no grid measure fits the box it returns no band, which can reflect numerical or grid effects rather than proven infeasibility.

With a bootstrap box of nominal level 98.1\%, \MLP{} covered the exact curve in 98.8\% (98.4--99.1) of realised-crossover datasets and 99.8\% (99.6--99.9) of control datasets at 32 walkers per node, and its coverage stayed at 98.9\% or above at all three budgets (99.4\%, 98.9\% and 99.1\% at 8, 32 and 128 in a replication; 99.8\% at all three in a holdout on new sizes). These bands are computed on a finite grid of atoms; a continuum outer relaxation, run on a subset of 1030 datasets, covered the exact curve in 1029.

\section{A certified crossover test}\label{sec:nodrop}\label{sec:cp}
A band answers ``where is $d$?''; a study usually wants ``does $d$ fall?''. Fix a margin, here 0.25, and let $t_0<t_1<\dots$ be the window times. The null hypothesis is that \emph{some} admissible measure shows no drop anywhere,
\begin{equation}
\exists\,\nu\ \text{admissible}:\quad d_\nu(t_j)\ge d_\nu(t_0)-0.25\ \ \forall\,j\ge1 .
\label{eq:null}
\end{equation}
If no such measure exists, every return curve consistent with the data drops by more than the margin somewhere in the window, and the test declares a crossover. For a fixed value of $d(t_0)$ condition~(\ref{eq:null}) is linear in $\nu$, so the null is decided by a one-parameter family of linear programmes. When the null stands, the test returns an explicit no-drop measure that fits the box, and the data with the positivity constraints do not suffice to certify a drop: the test abstains rather than guess. A search can also end inconclusive, which is never counted as a declaration (\SM\ Sec.~\ref{S-sup:nodrop}).

\emph{Finite-sample error control.} Walkers are independent and start uniformly, so the number of returns at a grid time is binomial with success probability $q(t)$. Clopper--Pearson intervals with miss probability $0.05/K$ at each of the $K$ grid times contain all $K$ values at once with probability at least 95\%, at any number of walkers. On that event the true measure is admissible, so a declared drop is real, in finite samples and even with a window chosen from the data, provided each declaration also excludes the no-drop measures off the atom grid. We certified this for every declaration: interval branch and bound on the dual multipliers over $s\in[0,\infty]$, recomputed in 100-bit ball arithmetic (Arb) on a box widened outward by a proven amount. All 2330 declarations of Table~\ref{tab:nodrop} and the power map (\SM\ Table~\ref{S-tab:cpmap}) passed. A declaration counts only after the continuum certificate passes; one that fails is reported as inconclusive.

\begin{table}[b]
\caption{Crossover tests on the exact Clopper--Pearson box (not the bootstrap box of \SM\ Table~\ref{S-tab:nodropS}, which uses the same seeds and gives other counts): datasets with a declared drop larger than 0.25, of 100 per row (300 for the controls), by walkers per node. Secant: a log-convexity bound through the box. Endpoint: band endpoints at two times. Joint and Global: Sec.~\ref{sec:nodrop}. Controls: a ring, a 2D torus and a 3D torus (exact drops at most 0.053).}
\label{tab:nodrop}
\begin{ruledtabular}
\begin{tabular}{lccccc}
Graph & Walkers & Secant & Endp. & Joint & Global \\
\hline
$C_{768}\times C_{16}$ & 8 & 0 & 0 & 0 & 1 \\
(2D to 1D) & 32 & 0 & 3 & 5 & 85 \\
 & 128 & 0 & 95 & 95 & 100 \\
$C_{160}\times C_8^2$ & 8 & 0 & 1 & 12 & 37 \\
(3D to 1D) & 32 & 1 & 83 & 100 & 100 \\
 & 128 & 52 & 100 & 100 & 100 \\
Controls & 32 & 0 & 0 & 0 & 0 \\
\end{tabular}
\end{ruledtabular}
\end{table}

\emph{Results.} At 32 walkers per node the global test declared the 2D crossover in 85 of 100 datasets (76.5--91.4), where tests that compare band endpoints at two times, or require one time to carry the drop for every measure, declared 3 and 5 on the same box (Table~\ref{tab:nodrop}). Across eight graphs its observed detection rate never fell as walkers were added, and it reached 100 of 100 at 512 walkers per node in every one. No drop was declared in 900 datasets whose exact drop is below the margin: 300 controls and 600 from three small products. Recomputed over the window each dataset actually used, the largest of those exact drops is 0.229, and 71 datasets had no window. What grows with the data is the detection rate; the level bound is fixed.

\emph{Near the margin} (CONFIRMATORY). As registered in its plan, this arm ran the joint positivity test (Table~\ref{tab:nodrop}) on the bootstrap box, not the certified global test, alongside finite-difference tests. On products with exact drops of 0.219 and 0.240 (null) and 0.271 and 0.286 (alternative), the only false declarations were 2 of 200 by forward differences at 128 walkers per node. No method detected the drops of 0.27--0.29, even at 4096 walkers per node (about $10^8$ walkers), although 20 datasets per cell leave detection rates up to 16.8\% compatible with that. For the joint test the smallest upper bound on the change $d(t_j)-d(t_0)$ averaged $-0.09$ to $-0.11$ at that budget, short of the $-0.25$ needed. Earlier global-test runs on small graphs with drops of 0.27--0.34 also declared nothing (\SM\ Sec.~\ref{S-sup:nodrop}). For the difference tests the alternative is effectively smaller (more walkers cannot fix this on a fixed grid): most of each drop lies between the last two grid times, so their noiseless contrasts are only 0.05--0.08 (central) and 0.12--0.16 (forward), below the margin (an exploratory reading; per-graph values in \SM\ Table~\ref{S-tab:t3arm3}). The arm does not separate sampling noise from limits of the grid or of the positivity class. The registered level bar (CP upper bound at most 10\% in every cell) failed formally at 4096 walkers per node only: a scope cut written before any result was read left 20 datasets there, too few to pass even with no declaration (at least 36 are needed; \SM\ Sec.~\ref{S-sup:t3}).

\emph{Ensembles} (CONFIRMATORY). To mimic triangulation practice we drew $M=10$, 40 and 160 geometries from each of four percolation ensembles and averaged their return curves (8 sampled starts or an exact trace per geometry). With exact traces, the global fit $a+b/(c+t)$ with a geometry jackknife covered 87\%, 83\% and 66\% pooled over the four ensembles (frozen window; re-selecting it changed little; 83--90\% with 8 sampled starts). The decline is concentrated in one ensemble (82.5\%, 58.5\%, 4.5\%), whose $d$ is nearly flat; the other three ended at 82--92\% at $M=160$ (\SM\ Sec.~\ref{S-sup:t3}), consistent with bias in the functional form there. \MLP{} on the mean curve, with a nominal bootstrap box over geometries and starts, covered 100\% in every cell but was 9--13 times wider at 160 geometries, though with sampled starts its box undercovered the mean curve at $M=10$ (92.5\% against a nominal 98.1\%). Adjacent differences covered 91--95\% from 40 geometries. The dimension of the mean curve and the mean of per-geometry dimensions are different targets (they differed by at most 0.015, but at $M=160$ with exact traces each band covered the other target in only 87--88\%), so a study must say which it reports. Coverage was scored against the mean of a fixed 600-geometry pool, not the generating distribution. This arm tests coverage, not crossover detection; no random-triangulation ensemble was run.

\section{Comparison with conventional estimators}\label{sec:budget}\label{sec:mech}
The usual alternatives to positivity are to smooth $\ln\hat q$ and differentiate, or to fit a functional form to $d_s(t)$. With a fixed grid, a bandwidth floor or a misspecified functional form leaves a bias that does not shrink with walkers, while the error bars do. An interval built from such an estimator covers its own probability limit, not the true curve, the textbook behaviour of a misspecified estimator \cite{huber1967,white1982}; bias-aware intervals \cite{ak2018,ak2020} exist precisely to widen for it.

\begin{figure}[t]
\includegraphics[width=\columnwidth]{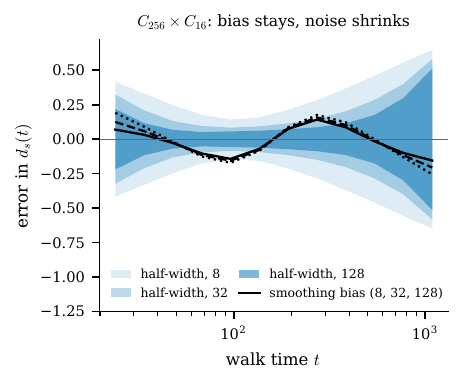}
\caption{Bias against noise for the smoothing band on $C_{256}\times C_{16}$ (100 datasets per budget). Lines: the smoothing bias $d_{\rm pop}(t)-d(t)$, mean over datasets, at 8 (dotted), 32 (dashed) and 128 (solid) walkers per node. Shading: the median half-width of the 95\% band, drawn about zero. In the crossover region the bias barely moves as walkers are added and the band narrows; at 128 walkers per node the magnitude of the mean bias is larger than the median half-width at $t=68,96,136,192,272$.}
\label{fig:budget}
\end{figure}

\emph{A smoothing band.} A local-quadratic band in $\ln t$ with a cross-validated bandwidth (\LQ{}) covered the exact curve through a crossover in 40.4\%, 19.6\% and 3.6\% of answered datasets at 8, 32 and 128 walkers per node, an ordering registered in advance and repeated in a replication and a holdout (\SM\ Table~\ref{S-tab:joint}). Scored against its own smoothed target it covered 94.7\%, 94.3\% and 93.0\%: the loss is bias. The bandwidth runs into the smallest value on the menu, about two grid steps, where the smoother applied to the exact returns gives 1.7625 at $t=96$ on $C_{256}\times C_{16}$ against the exact 1.8960, a bias of $-0.1335$ with no noise at all (Fig.~\ref{fig:budget}). Robust bias correction \cite{ccf2018} reduced the decline without removing it (83.5\%, 66.3\% and 47.5\% on six graphs).

\begin{table}[t]
\caption{Simultaneous coverage (\%) of the exact pointwise $d(t)$, nominal 95\%, pooled over $C_{256}\times C_{16}$, $C_{512}\times C_{16}$, $C_{128}\times C_8^2$ and $C_{256}\times C_8^2$ with fixed exact windows ($n=800$ per budget; \MLP{}: $n=160$). Last column: coverage of each estimator's own noiseless target at 128. \MLP{} uses a nominal 98.1\% bootstrap box, so its row is not a like-for-like 95\% comparison. CP intervals and drop power are in \SM\ Sec.~\ref{S-sup:t2}.}
\label{tab:t2}
\begin{ruledtabular}
\begin{tabular}{lcccc}
Estimator & 8 & 32 & 128 & own \\
\hline
\LQ{} (smoothing band) & 17.2 & 4.0 & 0.0 & 92.8 \\
Forward difference, delta & 93.6 & 95.5 & 94.1 & 94.1 \\
Central difference, delta & 93.8 & 94.5 & 91.8 & 95.6 \\
3-point window fit, jackknife & 87.6 & 89.0 & 87.9 & 91.1 \\
Fit $a+b\,e^{-t/c}$, jackknife & 47.9 & 18.2 & 0.5 & 89.1 \\
Fit $a+b/(c+t)$, jackknife & 27.0 & 3.8 & 0.0 & 90.2 \\
\MLP{} (positivity) & 100 & 98.8 & 99.4 & --- \\
\end{tabular}
\end{ruledtabular}
\end{table}

\emph{Practitioners' estimators on the same data.} The collapse comes from fixed bias, not from walker inference as such, as a registered comparison on four crossover graphs partly supports (Table~\ref{tab:t2}): finite differences held, both global fits collapsed, and the 3-point window fit met neither registered pattern. Forward or central finite differences of $\ln\hat q$ between adjacent grid times kept 91.8--95.5\% coverage at every budget with delta-method errors (90.2--95.4\% with bootstrap errors), with near-full power at 128 walkers per node. The global fits of $d_s(t)$ used in triangulation studies collapsed like the smoother, because a smooth form is misspecified through a real crossover. Finite differences are not immune: their grid bias (up to 0.012 forward, 0.047 central) will exceed their error at larger budgets, roughly hundreds to tens of thousands of walkers per node by a rough extrapolation, not a measurement. A difference over $[t_a,t_b]$ is the average of $d$ over $\ln t$ in that interval, so it smooths a sharp drop away. Better coverage needs a finer grid or an honest bias allowance. Positivity bounds avoid differentiation bias, but our \MLP{} bands have only measured coverage and pay in power (\SM\ Table~\ref{S-tab:t2s}) and, for ensembles, in width. Conversely, both global fits had 100\% drop power at 128 walkers per node while undercovering badly: detection alone does not show valid intervals.

\emph{Grid or bandwidth floor?} (CONFIRMATORY.) The bandwidth floor ($h\ge0.7$ in $\ln t$) contributes to the smoother's collapse, and grid density matters too: removing the floor restored coverage only on a grid with every integer $t$, where the cross-validated bandwidth drops to 0.10 and the band covers 93--94\% at all budgets, 7--8 times wider than with the floor (half-width 0.54 against 0.07 at 128 walkers per node). On our grid, and on one with ratio 1.1, no bandwidth rule tested (floored, unfloored or tuned to the derivative) exceeded 42\%. Forward differences held 91--96\% on all three grids, but on the integer grid their intervals were uninformative (half-width 95 at 128 walkers per node; \SM\ Sec.~\ref{S-sup:t3}).

\emph{Scale} (EXPLORATORY).\label{sec:t3scale} On one 3D percolation cluster with $N=1{,}174{,}514$, a dense eigensolve would take, by extrapolation, about two years and 11 TB, and exact traces about 82 days. In 900~s on one core, sampled walks (56 million walkers) gave relative standard errors of 0.06\%, 0.16\% and 0.40\% for $q(t)$ at $t=24$, 192 and 768, and SLQ (145 probes) gave 0.03\%, 0.09\% and 0.20\%: implying, under standard Monte Carlo scaling, three to four times less runtime for the same error. This compares precision in $q$, not in $d$ bands or crossover power; still, size alone does not justify walks. SLQ probe values are iid, so a bootstrap box like ours applies to them; the exact binomial guarantee is specific to walk counts.

\section{Limits}\label{sec:limits}\label{sec:rec}
The certified level holds for a number of walkers and a grid fixed in advance (it is not a sequential guarantee), with independent walkers, uniform random starts and a lazy walk on a connected undirected graph of known size $N$ (for the stationary mass), and it was exercised on tori and products of cycles only, with at least 8 walkers per node on graphs where exact computation is cheap, and with detections shown only for drops of 1 and 2 (nothing tested between 0.34 and 1); the ensemble arm used a bootstrap box, which is not exact. Near the margin none of the tested procedures detected a drop; the largest-budget cells held only 20 datasets each, the certified global test was not run there, and the level bar failed formally at 4096 walkers per node for lack of datasets. Where the operator is available, SLQ or exact methods may be more efficient, as our scale test illustrates. \MLP{} bands were scored with a nominal box only. Quantities that are not completely monotone, such as mean-squared displacements, are outside the method. A declared drop is a statement about this walk on this finite graph: equilibration alone depresses $d$, and a claim about geometry needs size scaling.

\section*{Pre-registration, data and code}
Plans were committed before each run. The level and power of the exact-box test, the decline of the smoothing band, the estimator comparison and the fine-grid, ensemble and near-margin arms were scored against bars fixed in advance; the bias analysis, the grid-bias extrapolation and the scale arm are exploratory. Labels, bars, amendments and failed predictions are in \SM\ Sec.~\ref{S-sup:bench} and Table~\ref{S-tab:ledger}. Code, plans and per-dataset results are public \cite{archive2026}: version 1.3, DOI \texttt{10.5281/zenodo.24705996}, mirrored at {\footnotesize\mbox{\url{github.com/mobluehq-llc/spectral-dimension-coverage}}}.

\section*{How these results were obtained}
We used blueMonster, a tool developed by MOBLUEHQ, Inc., to generate research topics and brainstorm ideas. The simulation code, the pre-registered plans, the analysis and the text were written with Claude large language models (Anthropic) under the author's direction; repeated rounds of LLM critiques, one of them a red-team round, were obtained from ChatGPT (OpenAI) and, from the fourth round on, Gemini (Google), and the checks they named are identified in the text and the \SM. The numbers in the text were checked against the committed result files. Software, independent verification and a reproducibility spot check are described in \SM\ Sec.~\ref{S-sup:soft}. The author takes responsibility for the content.

The author is an amateur, with no formal training in statistical physics or in statistics and no research publication in either. Much of this work was done while improving MOBLUEHQ's software tools, by using them on a real problem. His inexperience should invite heavy scepticism towards the methods and the claims: errors of a kind a trained researcher would not make are possible, and the checks described here lower that risk without removing it. He welcomes corrections.

\emph{Competing interests.} The author is the founder of MOBLUEHQ, Inc., which develops and intends to sell blueMonster.

\begin{acknowledgments}
The author thanks Dr Franti\v{s}ek Ga\v{s}par for kindly sharing Ref.~\cite{gk2022}, which made the comparison in \SM\ Sec.~\ref{S-sup:gk} possible. Any error in our reading or implementation of that work is the author's.
\end{acknowledgments}

\bibliography{refs}

\end{document}